\documentclass[a4paper,11pt]{article}
\usepackage{pos}

\usepackage{graphicx}
\usepackage{xcolor}

\newcommand{\missingref}[1]{\textcolor{red}{[?]}}
\newcommand{\sqrtsnn}{\ensuremath{\sqrt{s_{\mathrm{NN}}}}}
\newcommand{\pt}{\ensuremath{p_{\mathrm{T}}}}
\newcommand{\RAA}{\ensuremath{R_{\mathrm{AA}}}}
\newcommand{\ee}{\ensuremath{e^+e^-}}

\title{Conference highlights: jets}

\author{Adam Takacs}

\affiliation{CERN, Theoretical Physics Department,\\
CH-1211 Geneva 23, Switzerland}

\affiliation{Department of Physics and Technology, University of Bergen,\\
  PO-7803, 5020 Bergen, Norway}

\emailAdd{adam.takacs@cern.ch}

\abstract{I summarize selected highlights on jets presented at Hard Probes 2026 in Nashville, including precision baselines from electron-positron and proton-proton collisions, progress in the theoretical description of jet quenching and comparison to new measurements, the first jet quenching results from Oxygen collisions at RHIC and the LHC, a modification of the energy-energy correlator in proton-lead collisions, and new evidence for the response of the quark-gluon plasma to jets. Finally, I give an outlook on how to systematize medium response calculations.}

\FullConference{13th International Conference on Hard and Electromagnetic Probes of High-Energy Nuclear Collisions (HardProbes2026)\\
21-26 June 2026\\
Nashville, Tennessee, USA\\}

\begin{document}
\maketitle

\section{Introduction}
In high-energy heavy-ion collisions, nucleons melt into a short-lived droplet of deconfined matter, the quark-gluon plasma (QGP). Jets are produced in the same collisions at the earliest times, and their production can be calculated from first principles in perturbative QCD. Since jets are measured over a wide range of energies and angular scales, their modification is one of the most versatile probes of the QGP~\cite{Cunqueiro:2021wls,Cao:2024pxc,Mehtar-Tani:2025rty}.

In this contribution, I highlight some topics from the 13th International Conference on Hard and Electromagnetic Probes of High-Energy Nuclear Collisions (Hard Probes 2026), held at Vanderbilt University in Nashville, USA, on 22--26 June 2026.\footnote{\url{https://indico.cern.ch/event/1428985/}} It is not possible to include all contributions, and I focus on topics that I find especially interesting and expect to become important in the coming years. These are the baselines from \ee{} and pp collisions (Sec.~\ref{sec:baseline}), framework building for jet quenching (Sec.~\ref{sec:framework}), jets and their substructure in nucleus-nucleus (AA) collisions (Sec.~\ref{sec:AA}), light-ion collisions (Sec.~\ref{sec:OO}), jet substructure in proton-lead (pPb) collisions (Sec.~\ref{sec:pA}), and medium response (Sec.~\ref{sec:response}). For a broader overview, I refer to the experimental summary talks by V.~Bailey~\cite{Bailey}, L.~Havener~\cite{Havener}, and C.~Baldenegro~\cite{Baldenegro}, and to the theory summary talks by M.~van~Beekveld~\cite{Beekveld}, J.~Barata~\cite{Barata}, W.~Horowitz~\cite{Horowitz}, and Z.~Yang~\cite{Yang}.

\section{Baselines: from \ee{} to proton-proton collisions}
\label{sec:baseline}
Hard probes are at the center of this conference because their description relies on perturbative QCD, which is systematically improvable by going to higher orders in loops, logarithms, color, and power corrections. Theory has improved tremendously in recent years, from effective field theories, such as soft-collinear effective theory (SCET), e.g. ~\cite{Becher:2014oda}, to higher-order calculations (see, e.g., Ref.~\cite{NNLOJET:2025rno}) and parton showers with controlled logarithmic accuracy~\cite{Dasgupta:2020fwr,vanBeekveld:2024wws,Campbell:2022qmc}, see the summary talk by M.~van~Beekveld~\cite{Beekveld}. These improvements can be directly exploited as baselines (without medium effects) in heavy-ion collisions.

One example of this progress is the reanalysis of archived LEP data by the Electron-Positron Alliance. This includes high-resolution measurements of the track-based energy-energy correlator (EEC) and of thrust with archived data from ALEPH~\cite{Electron-PositronAlliance:2025fhk,Electron-PositronAlliance:2025hze} and DELPHI~\cite{Zhang:2025nlf}, as well as the first measurement of the one-point charge correlator~\cite{Zhang:2026vdo}. The \ee{} EEC is typically compared to SCET predictions with outstanding precision, now including track functions and non-perturbative corrections (for a review, see Ref.~\cite{Moult:2025nhu}). The DELPHI data were also compared to the new generation of PanScales showers~\cite{Dasgupta:2020fwr,vanBeekveld:2024wws}, showing very good agreement once next-to-next-to-leading logarithmic (NNLL) accuracy is reached. Notably, the NNLL showers describe the data with the world-average value of the strong coupling, $\alpha_s(M_Z)=0.118$, whereas standard tunes require a larger effective value~\cite{vanBeekveld:2024wws}. Since parton showers are more general purpose than analytic resummation, such comparisons are important steps toward precision baselines for many observables.

The archived data are also used to search for collectivity in \ee{} collisions. Interestingly, two-particle correlations at the $Z$ pole show no ridge~\cite{Electron-PositronAlliance:2019cpi}, while high-multiplicity events at $\sqrt{s}=183$--$209$~GeV hinted at a long-range near-side correlation~\cite{Electron-PositronAlliance:2023klx}. A new analysis focusing on $W^+W^-$ production finds a ridge-like modulation~\cite{Electron-positronAlliance:2026ile}. Such correlations might come from the hadronization of overlapping color strings in the final state. In pp collisions with multiple parton interactions, overlapping strings are present already from the initial stage, which could provide an alternative explanation of the collectivity signals in pp collisions (see Ref.~\cite{Grosse-Oetringhaus:2024bwr} for a review).

Another important baseline topic is multi-dimensional measurements. A typical example is the Lund jet plane and its variations~\cite{Dreyer:2018nbf,Cunqueiro:2023vxl}, which map the radiation pattern inside jets onto the plane of emission angle and transverse momentum and are closely related to analytic calculations~\cite{Lifson:2020gua}. Following earlier measurements~\cite{ATLAS:2020bbn,CMS:2023lpp}, new results were presented by LHCb~\cite{LHCb:2025mcq}, ALICE~\cite{Varga}, and STAR~\cite{Pottebaum}. These measurements are not trivial even in pp collisions, and in heavy-ion collisions, the large background makes the unfolding especially challenging~\cite{Falcao:2025jom}. First Lund plane results in PbPb collisions were recently reported by CMS~\cite{CMS:2026bmz}.

\section{Framework building for jet quenching}
\label{sec:framework}
Improving the theory of jet quenching is essential to correctly interpret the measurements, as it guides our intuition and provides a physical picture of how jets are modified in heavy-ion collisions. Three essential ingredients are the vacuum baseline of Sec.~\ref{sec:baseline}, the medium that jets traverse, and the jet-medium interaction. Oversimplifications typically happen in the description of the medium. Realistic media have flow, gradients, and feedback from the jet, while most theory frameworks assume a homogeneous QGP close to equilibrium, which is far from the actual heavy-ion environment. This oversimplification also appears in the jet-medium coupling, as some models assume a small medium and an expansion in the number of scatterings, while others assume a large medium. The goal of these quenching frameworks is to calculate scattering amplitudes in the QGP medium background, which involve scatterings and radiation, their higher-order corrections, and the back-reaction on the medium. See the summary talks by J.~Barata~\cite{Barata} and W.~Horowitz~\cite{Horowitz}. The aim is to establish a perturbative framework for hard probes that is as systematically improvable as the one in pp collisions. Perturbative here does not mean that the medium, or its interaction with the jet, is weakly coupled. Rather, the hardness of the probe provides the scale separation needed to define a perturbative expansion. While most models are still based on leading-order (LO) pictures, the current frontier is to automate LO calculations and to go to higher orders.

\begin{figure}[t]
    \centering
    \includegraphics[width=0.8\textwidth]{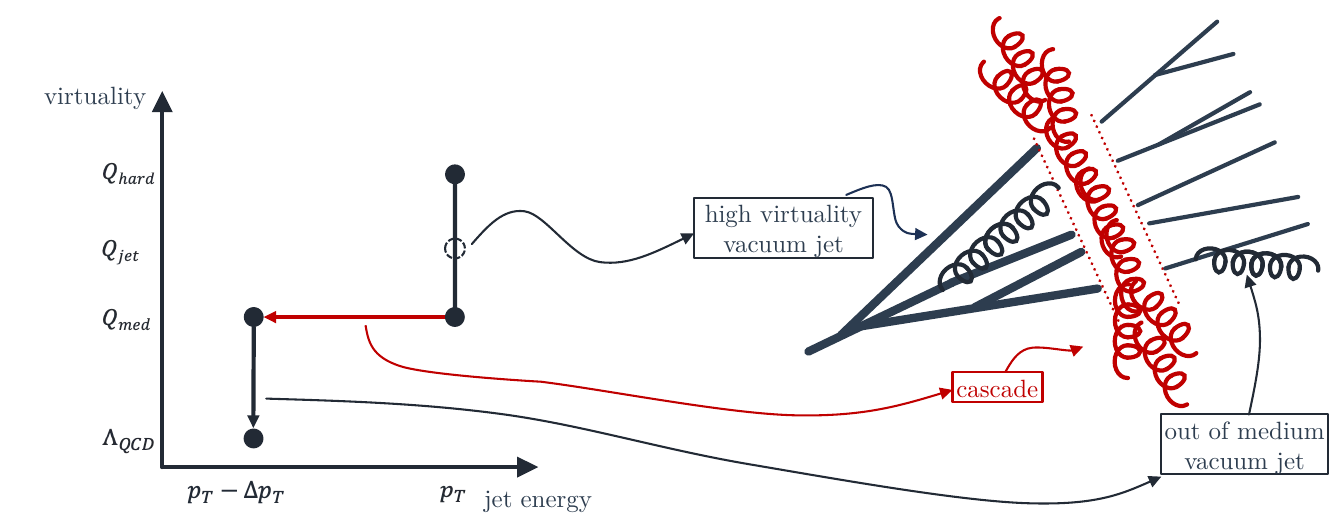} \\
    \includegraphics[width=0.8\textwidth]{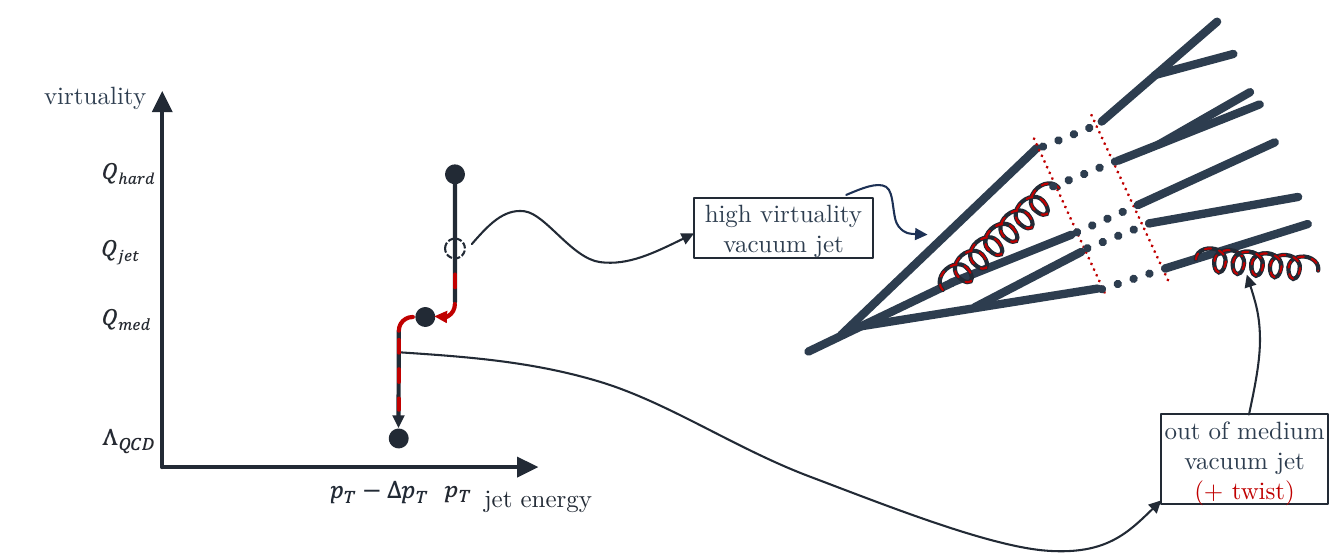}
    \caption{Illustration of the jet evolution in the plane of virtuality and jet energy in a large (top) and a small (bottom) QCD medium. Medium-induced effects are shown in red. See the text for details.}
    \label{fig:picture}
\end{figure}

Figure~\ref{fig:picture} (top) summarizes our best current knowledge of jet evolution in a simplified heavy-ion environment. Jets are created at a hard scale $Q_{\rm hard}\sim\pt$ and evolve in virtuality down to the jet scale $Q_{\rm jet}\sim\pt R$ following the DGLAP evolution, without medium interference, since $Q_{\rm jet}\gg Q_{\rm med}$ for energetic jets. Close to the medium scale $Q_{\rm med}$, the medium resolves the jet constituents~\cite{Mehtar-Tani:2010ebp,Casalderrey-Solana:2012evi}, which lose energy through medium-induced radiation~\cite{Baier:1996kr,Zakharov:1996fv}. This radiation broadens to large angles and drives energy outside of the jet~\cite{Blaizot:2013hx}. As this cascade evolves in energy rather than in virtuality, it results in significant energy loss in a large medium. If $Q_{\rm med}\gg\Lambda_{\rm QCD}$, the resolved partons continue a vacuum-like evolution outside of the medium~\cite{Caucal:2018dla,Caucal:2019uvr}. In a small medium, Fig.~\ref{fig:picture} (bottom), the energy evolution has a smaller effect, and one instead focuses on how the virtuality evolution is corrected close to $Q_{\rm med}$, described by higher-twist corrections to DGLAP evolution~\cite{Guo:2000nz,Wang:2001ifa,Idilbi:2008vm,Majumder:2013re,Ovanesyan:2011xy,Ke:2023ixa,Vaidya:2020lih}. This picture connects well with MC event generators, which evolve jets in several stages~\cite{JETSCAPE:2017eso,Putschke:2019yrg,Caucal:2018ofz}.

The building blocks of this picture are being improved. M.~Leit\~ao presented a numerical calculation of the in-medium $1\to2$ splitting beyond the soft, large-$N_c$, and harmonic-oscillator approximations at once~\cite{Leitao:2026fgh}, extending earlier leading-order calculations~\cite{Caron-Huot:2010qjx,Andres:2020vxs,Isaksen:2022pkj,Isaksen:2023nlr}. Such kernels are direct ingredients of energy loss and EEC calculations and of MC generators. N.~Neher presented the analogous calculation for medium-induced photon emission, relevant for EECs involving photons~\cite{Neher}. Furthermore, J.~Bahder, H.~Rahman, and I.~Danhoni discussed jet drift and broadening in an inhomogeneous, flowing medium~\cite{Antiporda:2021hpk,Bahder:2024jpa,Rahman:2025dbn,Danhoni:2026gve} (see also Refs.~\cite{Sadofyev:2021ohn,Barata:2022krd,Andres:2022ndd}), while C.~Lamas and F.~Lindenbauer showed how the pre-equilibrium stage, far from local equilibrium, modifies momentum broadening and medium-induced radiation~\cite{Boguslavski:2024ezg,Avramescu:2026fgv,Avramescu:2026qro,Barata:2025agq}. These corrections will make it possible to interface jet quenching models with more realistic, evolving heavy-ion backgrounds, which is especially important for precision predictions and for small collision systems, where out-of-equilibrium corrections are expected to be relatively more important.

\section{Jets and their substructure in nucleus-nucleus collisions}
\label{sec:AA}

\paragraph{Substructure-dependent energy loss.}
ATLAS refined its measurement of the suppression of large-radius ($R=1.0$) jets as a function of their substructure~\cite{ATLAS:2025svn}, extending earlier results~\cite{ATLAS:2022vii,ATLAS:2023hso} to smaller angular separations $\Delta R_{12}$ between the two leading subjets. The jet \RAA{} decreases with $\Delta R_{12}$ for $0.01\lesssim\Delta R_{12}\lesssim0.2$ and is approximately constant above. These data were described by D.~Costa, combining the more precise NLO vacuum baseline with the energy loss of the two subjets~\cite{Apolinario:2026hff}, and by X.-P.~Duan, in whose approach energy loss scales with the subjet multiplicity~\cite{Duan:2026nvr}. In both works, energy loss depends on the number of hard color sources, but only if the medium resolves (decoheres) them. These and earlier works~\cite{Mehtar-Tani:2017ypq,Hulcher:2017cpt,Caucal:2019uvr,Mehtar-Tani:2021fud} established that jets with more resolved substructure lose more energy, and that substructure measurements can constrain fundamental medium properties, such as its color resolution power. Similarly interesting, ALICE presented precise multi-dimensional, infrared- and collinear-safe fragmentation measurements, namely the subjet fragmentation~\cite{Bergmann} and the jet energy flow, which narrows significantly in PbPb collisions~\cite{ALICE:2026smt}.

\paragraph{Multi-stage evolution.}
N.~Madureira presented an update of CoLBT-hydro~\cite{Chen:2017zte}, which now includes the third stage of jet evolution, i.e., the shower first evolves in vacuum down to a medium scale $Q_M=2$~GeV, then particles propagates through the QGP, and finally continues its vacuum evolution after leaving the medium~\cite{Yang:2026bsk}, as in Fig.~\ref{fig:picture}. This out-of-medium stage improves the description of various jet, hadron, and substructure observables, including the jet EEC measured by CMS~\cite{CMS:2024ovv}. Other models, such as JetMed~\cite{Caucal:2018dla,Caucal:2019uvr}, already include this stage based on theoretical arguments, and these results show that phenomenology further supports it. STAR presented the EEC in RuRu and ZrZr collisions at $\sqrtsnn=200$~GeV~\cite{Tamis}. These isobars are smaller than the nuclei typically used in heavy-ion collisions, and comparing them may give access to their differences in nuclear structure~\cite{STAR:2021mii,Zhang:2021kxj,Giacalone:2021udy}.

\paragraph{Full-event observables.}
A long-standing challenge is to simultaneously describe the nuclear modification factor and the elliptic flow $v_2$ of high-\pt{} hadrons and jets~\cite{Noronha-Hostler:2016eow}. In recent years, significant progress came from interfacing quenching models with realistic hydrodynamic descriptions of the heavy-ion bulk. For example, the JETSCAPE collaboration showed their successful description of \RAA{} and $v_2$ for both hadrons and jets~\cite{Tachibana,Datta:2025gql}. Similar performance is expected from other MC frameworks however it has to be shown. An important ingredient is the separation of the early, vacuum-like stage from the in-medium evolution of the resolved partons~\cite{JETSCAPE:2022jer}, as in Fig.~\ref{fig:picture}. Semi-analytic, longitudinal energy-loss-based approaches traditionally struggle describe hadron \RAA{} and $v_2$ without unphysical delayed quenching, or non-trivial temperature dependence of the jet-medium coupling. Recent progression showed simultaneous jet \RAA{} and $v_2$, and hadron \RAA{} description, but still struggle with hadron $v_2$~\cite{Mehtar-Tani:2024jtd,Pablos:2025cli}. This points towards some important ingredient that is included in MCs but not in the longitudinal energy loss framework. Joint soft and hard Bayesian analyses show that hard observables are sensitive to the medium properties, and therefore the medium and quenching parameters have to be extracted consistently~\cite{Du:2026xcb}. The JETSCAPE collaboration also presented the X-SCAPE framework for small systems~\cite{JETSCAPE:2024dgu}, which correlates the soft and hard sectors with exact energy-momentum conservation, and used it to study event-activity biases in dAu collisions~\cite{Dolan}. In addition, ATLAS showed how the event geometry can bias dijet measurements in pPb collisions~\cite{Jirasek}, and presented dijet measurements extending to forward rapidity, which help to discriminate quark and gluon jets~\cite{Pauwels}. 

\section{Light-ion collisions}
\label{sec:OO}
Light-ion collisions offer a way to address the small-system puzzle. While hydrodynamics and jet quenching are well established in large systems (e.g., AuAu and PbPb), QGP-like signals, such as collective flow and strangeness enhancement, are also observed in high-multiplicity pp and pPb collisions~\cite{CMS:2010ifv,ALICE:2016fzo,Nagle:2018nvi,Grosse-Oetringhaus:2024bwr}. However, to date, there has been no evidence of energy loss for high-\pt{} probes in these small systems~\cite{ATLAS:2014cpa,ALICE:2017svf}. A further complication is the observed $v_2$ of these very same high-\pt{} probes, which is traditionally attributed to path-length-dependent energy loss. Searches for energy loss in small systems are hindered by the small magnitude of the expected signals and by biases in centrality determination in peripheral AA collisions~\cite{Loizides:2017sqq,ALICE:2018ekf}. Light-ion collisions circumvent both problems~\cite{Brewer:2021kiv}. Multiplicities in central OO collisions are comparable to those in peripheral PbPb collisions, and sizable effects are expected even in minimum-bias collisions~\cite{Huss:2020dwe,Huss:2020whe}, which are free from centrality selection bias. The LHC recorded OO, NeNe, and pO collisions in July 2025, and RHIC concluded its operations in February 2026 with a final OO run.\footnote{\url{https://www.bnl.gov/newsroom/news.php?a=222794}}

The soft bulk of these collisions is well described by hydrodynamics~\cite{Giacalone:2024luz,ALICE:2025luc,CMS:2025tga,ATLAS:2025nnt}. Turning to hard probes, CMS observed a clear suppression of charged hadrons in OO collisions at $\sqrtsnn=5.36$~TeV, in better agreement with energy loss models than with baseline calculations accounting only for nuclear parton distribution functions (nPDFs)~\cite{CMS:2025bta,CMS:2026qef}. ALICE employed an alternative approach by comparing $\pi^0$ production in OO and pO collisions. The double ratio $R_{\rm OO}/R_{\rm pO}^2$, in which cold nuclear matter effects and pQCD baseline uncertainties largely cancel, reveals a striking suppression with a significance of $4.9\sigma$~\cite{ALICE:2026zck}. For completeness, ATLAS observed a centrality-dependent dijet momentum imbalance in OO and NeNe collisions with high statistical significance~\cite{ATLAS:2026fos}, and ALICE presented measurements of the jet \RAA{} for $R=0.2$ and $0.4$~\cite{Landou}. At $\sqrtsnn=200$~GeV, STAR found evidence for jet quenching in OO collisions~\cite{STAR:2026nfy,Nie}. Finally, sPHENIX presented its first measurement of the jet \RAA{} in OO collisions, remarkably using data recorded only a few months before the conference~\cite{sPHENIX:2026ooj}. Measurements of the azimuthal anisotropies $v_2$ and $v_3$ of charged hadrons up to $\pt=50$~GeV by CMS~\cite{CMS:2026yxj} and of jets by ATLAS~\cite{ATLAS:2026mdt}, together with measurements of photon-hadron correlations~\cite{ATLAS:2026oau}, will further constrain the path-length dependence of energy loss. Many more analyses of the oxygen data are anticipated, particularly studies of jet substructure aimed at probing the system-size dependence of the medium's resolving power, the coherence angle, the medium response, and hard scatterings off medium constituents.

The discovery of jet quenching in light-ion collisions was truly a community effort, supported by numerous theoretical predictions and baseline calculations~\cite{Katz:2019qwv,Huss:2020dwe,Huss:2020whe,Zakharov:2021uza,Brewer:2021tyv,Ke:2022gkq,Vitev:2023nti,Xie:2022fak,Ogrodnik:2024qug,Gebhard:2024flv,Mazeliauskas:2025clt,vanderSchee:2025hoe,Pablos:2025cli,Faraday:2025prr,Jonas:2026yoz,Kudinoor:2026wcs}. The success of the hydrodynamic description of the bulk, which also underpins many jet quenching models, together with the clear suppression of hard probes, convinces us that a QGP droplet is indeed formed in OO collisions.

\section{Jet substructure in proton-lead collisions}
\label{sec:pA}
The search for quenching effects extends to even smaller systems. There were no pPb collisions during Run~3 of the LHC, and new pPb data are expected in Run~4~\cite{dEnterria:2025jgm}. In such systems, energy loss is a small effect, and the dominant modification is expected to occur in the virtuality evolution (see the bottom panel of Fig.~\ref{fig:picture}).

ALICE presented a surprising and intriguing result, namely the first measurement of the jet EEC in pPb collisions~\cite{ALICE:2026giw}. While earlier measurements of jets and their substructure in pPb collisions revealed no modification relative to pp collisions~\cite{ATLAS:2014cpa,ATLAS:2017pgl,ALICE:2017svf}, the EEC of jets with $20<\pt<40$~GeV is enhanced at large angles and suppressed at small angles similar to the modifications in heavy-ion collisions. EECs had previously been proposed as probes of cold nuclear matter in Ref.~\cite{Devereaux:2023vjz}. The observed modification is more of a hint than a clear signal, but it has been extensively cross-checked and shows no significant dependence on the track-\pt{} threshold, jet rapidity, or event activity. Measurements of charged EECs indicate that these cold nuclear matter effects are independent of charge~\cite{ALICE:2026zyx}.

This hint has motivated numerous theoretical studies. Reference~\cite{Andres:2024xvk} presented a framework based on the light-ray operator product expansion, in which the leading correction at large angles arises from twist-4 operators and scales as $\theta^2$, consistent with the data. The framework does not determine the origin or magnitude of this correction, but once fitted to the data, it closely reproduces the observed angular dependence and predicts the dependence on jet \pt{}, $R$, and flavor. Reference~\cite{Ke:2025ibt} presented a framework based on SCET$_{\rm G}$ and the opacity expansion that directly calculates the leading twist-4 correction, including renormalization group (RG) evolution, under the assumption that a tiny QGP droplet is formed. This approach describes the \pt{} dependence but predicts a somewhat smaller modification than observed at large angles. Related results for heavy-quark EECs were also discussed~\cite{Vitev:2026xro}. References~\cite{Fu:2024pic,Fu:2025gxu} employed a similar approach without RG evolution and found that both cold nuclear matter and a mini-QGP could account for the large-angle enhancement. Meanwhile, Ref.~\cite{Barata:2024wsu} employed the BDMPS-Z formalism, originally derived for a large medium, together with a modified hadronization prescription, finding good agreement with the fitted data but found some tension with the observed \pt{} dependence. The origin of the modification thus remains unclear. An interesting additional piece of evidence comes from CMS, which observed no modification of $Z$-hadron correlations in pPb relative to pp collisions, despite the somewhat similar kinematics~\cite{Devereaux}. Future measurements of jet substructure in pPb collisions during Run~4 will be crucial for clarifying the picture.

\section{Jet thermalization and medium response}
\label{sec:response}
Medium response bridges jets and the heavy-ion bulk. Jets lose energy, and the central question is what happens to that energy (see the summary talk by Z.~Yang~\cite{Yang}). In strongly coupled approaches based on AdS/CFT, the lost energy perturbs the metric, which rapidly relaxes into a hydrodynamic wake~\cite{Chesler:2007an,Chesler:2007sv,Chesler:2014jva}. In practice, the Hybrid model~\cite{Casalderrey-Solana:2014bpa} assumes that the lost energy thermalizes instantaneously and accounts for it by adding particles at freeze-out around the jet. More recent developments incorporate the hydrodynamic response~\cite{Casalderrey-Solana:2016jvj,Casalderrey-Solana:2020rsj}, which can also be evolved concurrently alongside the bulk~\cite{Tachibana:2017syd,Chen:2017zte,Tachibana:2020mtb}. In weakly coupled approaches, the lost energy is spread around jets through $2\to2$ scatterings with medium constituents, as described by variants of the linearized Boltzmann equation in models such as JEWEL, LBT, and MARTINI~\cite{Zapp:2012ak,KunnawalkamElayavalli:2017hxo,He:2015pra,Schenke:2009gb,Park:2018acg}. In practice, these models include only a few scatterings, do not necessarily satisfy detailed balance, and often transfer partons below a certain soft energy scale to hydrodynamics. Despite their clear differences, both pictures exhibit the same qualitative features, namely energy deposition at large angles around the jet (resembling a Mach cone) and energy depletion behind it (resembling a diffusion wake)~\cite{Casalderrey-Solana:2004fdk,Stoecker:2004qu,Betz:2008ka}. K.~Pala presented a first implementation of jets with parametrized energy loss in the CCAKE hydrodynamic framework~\cite{Plumberg:2024leb}, which yields the same flow patterns~\cite{Pala}. Future theoretical improvements are expected as the same high-temperature QCD kinetic theory~\cite{Arnold:2002zm}, that describes microscopic thermalization of the heavy ion bulk~\cite{Berges:2020fwq}, can be used to equilibrate jet-like perturbations~\cite{Mehtar-Tani:2022zwf,Zhou:2024ysb,Soudi:2025lei,Soudi:2026fls}.

Experiments have long searched for signatures of medium response~\cite{CMS:2018mqn,ATLAS:2020wmg,CMS:2021otx,ATLAS:2024prm}. CMS observed a significant modification of the distribution of hadrons with $1<\pt<2$~GeV in $Z$+jet events in PbPb collisions, finding an excess of soft particles at large angles around the recoiling jet~\cite{CMS:2025dua}. CMS also measured particle depletion behind jets in dijet events~\cite{CMS:2026mur}, following the proposals in Refs.~\cite{Pablos:2019ngg,Yang:2025dqu}. By selecting dijets with a rapidity gap, one can separate the wake of one jet from the diffusion wake of the other. Using this approach, CMS established the depletion of particles behind the jet with a significance exceeding $5\sigma$. However, various models reproduce the signal qualitatively, regardless of whether they employ a weakly or strongly coupled description. Alternative methods have also been explored. ALICE studied the hadrochemistry of soft particles around jets~\cite{Cantway:2025yao}. A hydrodynamized medium response should exhibit signatures characteristic of the bulk, such as baryon and strangeness enhancement~\cite{Luo:2021voy}, although it remains unclear whether the converse is also true. A further challenge in such measurements is disentangling the uncorrelated underlying event from jet-induced effects, given their substantial overlap. The role of medium response was also discussed in the context of the flavor hierarchy of jet EECs~\cite{Xing:2024yrb} and interferometry~\cite{Zhu}. Finally, predictions from the Hybrid model were presented for OO collisions~\cite{Kudinoor:2026wcs,Hulcher:2026dht}. In this model, perturbative elastic Moli\`ere scatterings~\cite{DEramo:2018eoy} are necessary to describe hadron suppression, and the EEC at large angular separations is sensitive to these rare, large-angle scatterings. Other models, such as JEWEL or LBT, which implements the same elastic scattering formulas, yield quite different predictions. Hard medium induced emissions are also expected to contribute~\cite{Barata:2021wuf}. A measurement of the EEC at large angular separations is needed to clarify the picture and could help establish whether jets can resolve the partonic constituents of the QGP, even if the QGP is strongly coupled.

\paragraph{Outlook.}
Experimental precision now requires a systematic description of energy loss together with the soft and hard medium response. Although current models are phenomenologically successful, they oversimplify the available first-principles theory. On the strong-coupling side, the results of Chesler and Yaffe~\cite{Chesler:2007an,Chesler:2007sv} should be revisited and implemented in MC generators. On the weak-coupling side, the QCD effective kinetic theory (EKT)~\cite{Arnold:2002zm}, our best microscopic understanding of equilibration, has already proven its ability to describe the rapid thermalization in heavy-ion collisions~\cite{Kurkela:2015qoa,Kurkela:2018wud} (for reviews, see Refs.~\cite{Schlichting:2019abc,Berges:2020fwq}). The same framework applies to jets~\cite{Schlichting:2020lef,Mehtar-Tani:2022zwf,Zhou:2024ysb,Boguslavski:2025ylx}, describing the soft and hard sectors and their connection within a single framework. The equilibrating parton shower of Refs.~\cite{Soudi:2025lei,Soudi:2026fls} is a Monte Carlo implementation that contains both energy loss and jet equilibration. Partons undergo elastic scatterings (with recoils and holes) and radiation (splittings and mergings) satisfying detailed balance, and therefore the jet fully equilibrates at late times. Once coarse grained, the deposited energy evolves similarly to hydrodynamics, while the description remains valid far from equilibrium. Since the method is based on MC sampling, it is straightforward to interface it with phenomenological workflows, and it is expected to have an impact on the interpretation of medium response signals.

\section{Summary}
I reviewed selected jet highlights of Hard Probes 2026. Precision baselines from \ee{} and pp collisions, including the reanalysis of archived LEP data and multi-dimensional substructure measurements, are essential before interpreting jet modification in heavy-ion collisions. The theory of jet quenching is progressing from leading-order pictures toward systematically improvable calculations in realistic heavy-ion background, and our multi-stage picture of jet evolution, Fig.~\ref{fig:picture}, is increasingly supported by data. The first results from Oxygen collisions at RHIC and the LHC were an important part of this year's conference, and they establish jet quenching in OO collisions. I also highlighted an interesting hint of jet substructure modification in pPb collisions, which calls for further studies, and the new evidence for the depletion of particles behind jets, a medium response sourced by jet energy loss. Many of these questions will be discussed further at the CERN Theory Institute ``A decade of jet substructure in heavy-ion collisions'' in December 2026.\footnote{\url{https://indico.cern.ch/event/1642882/}}

\section*{Acknowledgements}
I thank the organizers for the invitation and all speakers for their contributions. I am grateful to J.~Barata, H.~Bossi, Y.~Chen, M.~Connors, W.~Fan, O.~Garcia, W.~Ke, R.~Kunnawalkam Elayavalli, Y.-J.~Lee, E.~Lesser, R.~Longo, I.~Mooney, C.~McGinn, L.~Cunqueiro Mendez, D.~Pablos, D.~Perepelitsa, K.~Rajagopal, and N.~Zardoshti for their support and useful feedback while I was preparing the talk.
This work is supported by the Research Council of Norway through the FRIPRO project PreciseJets. 

\bibliographystyle{JHEP}
\bibliography{ref_med,ref_vac,HP2026_jets_highlights} 

\end{document}